\documentclass[conference, a4paper]{IEEEtran}
\IEEEoverridecommandlockouts

\usepackage{cite}
\usepackage{amsmath,amssymb,amsfonts}
\usepackage{graphicx}
\usepackage{booktabs}
\usepackage{bm}
\usepackage[utf8]{inputenc}
\usepackage{siunitx}

\newcommand{\set}{\mathcal}

\DeclareMathOperator*{\maximize}{maximize}

\usepackage[nopostdot,nogroupskip,style=super,nonumberlist,acronym]{glossaries}
\newacronym{eo}{EO}{Earth Observation}
\newacronym{gs}{GS}{Ground Station}
\newacronym{flop}{FLOP}{Floating Point Operation}
\newacronym{bsp}{BSP}{Bulk-Synchronous Parallel}
\newacronym{rv}{RV}{Random Variable}
\newacronym{cdf}{CDF}{Cumulative Density Function}

\newacronym{mgf}{MGF}{Moment Generating Function}
\def\BibTeX{{\rm B\kern-.05em{\sc i\kern-.025em b}\kern-.08em
    T\kern-.1667em\lower.7ex\hbox{E}\kern-.125emX}}
\newacronym{3gpp}{3GPP}{3rd Generation Partnership Project}    
\newacronym{6g}{6G}{sixth generation of mobile networks}
\newacronym{awgn}{AWGN}{additive white Gaussian noise}
\newacronym{ber}{BER}{bit error rate}
\newacronym{bler}{BLER}{block error rate}
\newacronym{cml}{CML}{commercial microwave link}
\newacronym{iot}{IoT}{Internet of Things}
\newacronym{isac}{ISAC}{Integrated Sensing and Communications}
\newacronym{ntn}{NTN}{Non-Terrestrial Network}
\newacronym{leo}{LEO}{Low Earth Orbit}
\newacronym{vleo}{VLEO}{Very Low Earth Orbit}
\newacronym{geo}{GEO}{Geosynchronous Earth Orbit}
\newacronym{isl}{ISL}{Inter-Satellite Link}
\newacronym{gsl}{GSL}{Ground-to-Satellite Link}
\newacronym{qos}{QoS}{Quality of Service}
\newacronym{ofdma}{OFDMA}{Orthogonal Frequency-Division Multiple Access}
\newacronym{b5g}{B5G}{5G and Beyond}
\newacronym{mimo}{MIMO}{Multiple-Input Multiple-Output}
\newacronym{mcs}{MCS}{modulation and coding scheme}
\newacronym{embb}{eMBB}{Enhanced Mobile Broadband}
\newacronym{ue}{UE}{User Equipment}
\newacronym{nr}{NR}{New Radio}
\newacronym{gap}{GAP}{Generalized Assignment Problem}
\newacronym{mgap}{MGAP}{Multi-Level Generalized Assignment Problem}
\newacronym{ml}{ML}{machine learning}
\newacronym{csi}{CSI}{channel state information}    
\newacronym{ran}{RAN}{radio access network}
\newacronym{5g}{5G}{the 5th generation of mobile networks}
\newacronym{uav}{UAV}{unmanned aerial vehicle}
\newacronym{snr}{SNR}{signal-to-noise ratio}
\newacronym{ra}{RA}{resource allocation}
\newacronym{rssi}{RSSI}{received signal strength indicator}
\newacronym{rva}{RV}{random variable}
\newacronym{ul}{UL}{uplink}
\newacronym{dl}{DL}{downlink}
\newacronym{mle}{MLE}{maximum likelihood estimator}
\newacronym{crb}{CRB}{Cramér-Rao bound}
\newacronym{mse}{MSE}{mean-squared error}
\newacronym{nmse}{NMSE}{normalized mean-squared error}
\newacronym{ppp}{PPP}{Poisson point process}
\newacronym{milp}{MILP}{mixed-integer linear problem}
\newacronym{rtt}{RTT}{round-trip time}
\newacronym{noma}{NOMA}{non-orthogonal multiple access}
\newacronym{jmra}{JMRA}{joint matching and resource allocation}
\newacronym{dmrab}{DMRAB}{disjoint matching and resource allocation benchmark}
\newacronym{kpi}{KPI}{key performance indicator}
\newacronym{dtmc}{DTMC}{discrete-time Markov chain}
\newacronym{sca}{SCA}{successive convex approximation}
\newacronym{dt}{DT}{digital twin}
\newacronym{mlp}{MLP}{Maximum Likelihood Prediction}
\newacronym{pt}{PT}{physical twin}
\newacronym{zoh}{ZoH}{Zero-order Hold}
\newacronym{mc}{MC}{Monte Carlo}
\newacronym{d2d}{D2D}{direct-to-device}
\newacronym{swp}{SWP}{sensing-without-prediction}

\begin{document}

\title{Exploiting Digital Twins for Rain-Aware Resource Allocation in Multi-Band Non-Terrestrial Networks}

\author{\IEEEauthorblockN{Thomas Gundgaard Mulvad\IEEEauthorrefmark{1}, Nicolai Dalsgaard Lyholm\IEEEauthorrefmark{1}, Beatriz Soret\IEEEauthorrefmark{2}\IEEEauthorrefmark{1},\\ Yan Kyaw Tun\IEEEauthorrefmark{1}, Cedomir Stefanovic\IEEEauthorrefmark{1}, and Israel Leyva-Mayorga\IEEEauthorrefmark{1}}
\IEEEauthorblockA{\IEEEauthorrefmark{1} Department of Electronic Systems, Aalborg University, Denmark\\
\IEEEauthorrefmark{2}Telecommunications Research Institute, University of Málaga, Spain \\
Emails: \{tgm, ndly, bsa, ykt, cs, ilm\}@es.aau.dk,  
} 
}

\maketitle

\begin{abstract}

\gls{leo}-based \glspl{ntn} enable 6G global coverage, but face capacity limits in the scarce S-band. Multi-layer deployments combining S- and K-band satellites can solve this by accessing a broader bandwidth, but K-band signals suffer rain attenuation, introducing uncertainty in \gls{ra} and increasing \gls{qos} violations. Pilot-based sensing can mitigate uncertainty, but introduces service interruptions, motivating \gls{dt}-based rain prediction to reduce sensing frequency. This paper evaluates four \gls{dt} variants for rain-aware \gls{ra} in a dual-band \gls{ntn}. 
We identify Soft-\gls{mlp} as the most accurate rain predictor, characterize the operating regime of the \gls{ra} problem, and quantify how Soft-\gls{mlp}'s \gls{qos} violation rate degrades with \gls{dt} staleness against perfect-knowledge \gls{pt} and \gls{swp} baselines. Results show that \gls{qos} constraints are satisfied for per-user throughput requirements up to $100$ kbps, beyond which violations grow rapidly regardless of the rain knowledge. 
Within this regime, the violation excess of Soft-\gls{mlp} over \gls{pt}-perfect remains below 2\% within $5$ minutes of staleness, and lower than \gls{swp} within $6.5$ or $9.5$ minutes, depending on the pilot length. Hence, infrequent \gls{dt} synchronization can match frequent sensing, while avoiding the short service interruptions caused by pilot transmission.
\end{abstract}

\section{Introduction}
\glsresetall

\glspl{ntn} are a key component of the upcoming 6G network infrastructure, with multi-layer and multi-band satellite constellations in \gls{leo} combining K-band and S-band orbital shells to utilize their complementary spectral properties and spatial diversity. K-band enables higher throughput than S-band due to its larger bandwidth, but is also susceptible to rain-induced attenuation, thus introducing link uncertainty. Prior works show that pilot-based sensing from K-band satellites greatly improves \gls{ra} by extracting knowledge of the current storms, however  the amount and frequency of resources reserved for pilot transmission must be optimized to avoid introducing a large overhead that could be utilized for communication~\cite{leyva-mayorgaISACPoweredDistributedMatching2025}. This motivates the use of a \gls{dt} that predicts the rain-induced attenuation, reducing the sensing frequency and thus the associated overhead and service interruptions.

\Glspl{dt} are virtual representations of the physical world (called the \emph{\gls{pt}}), which possess diverse functionalities such as prediction, forecasting, and actuation~\cite{jonesCharacterisingDigitalTwin2020}.  Unlike traditional models, \glspl{dt} follow a \emph{lifecycle}: they must be trained (i.e., calibrated) and  synchronized with the state of the physical twin. By reaching a sufficient level of detail (i.e., fidelity), \glspl{dt} enable testing and optimization of network configurations in a controlled digital environment before applying them to the real system. 
\Glspl{dt} have shown potential for \gls{ra} in \gls{ntn}, for instance, by using deep neural networks for traffic prediction and \gls{ra} between broadband and low latency services~\cite{Al-25}. However, the use of \glspl{dt} for predicting the wireless environment (i.e., channel states) in \gls{ntn} remains largely unexplored, but constitutes a promising solution to increasing the efficiency of \gls{ntn}. Namely, an optimal rate-reliability can only be achieved by removing channel uncertainty~\cite{Tijana26}.

Two of the major open questions in the \gls{dt} literature are: 1) what constitutes an efficient prediction method? and 2) how many resources should be allocated for \gls{dt}-\gls{pt} synchronization? Presently, the answer to these questions depends on the \gls{dt} model structure and the system functionalities employing the \gls{dt} outputs.

\begin{figure}
    \begin{center}
        \includegraphics[width=0.7\linewidth]{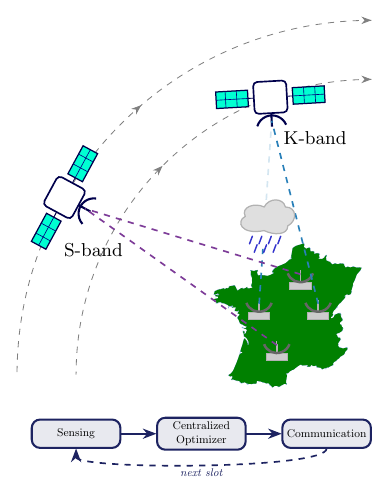}    %
        \caption{Multi-layer dual-band \gls{ntn} with K- and S-band satellites. Rain attenuation on K-band links.} 
        \label{fig:system}
    \end{center}
\end{figure}

In this paper, we aim to address these questions in a satellite communication scenario with a multi-layer constellation, illustrated in Fig.~\ref{fig:system}, providing \gls{d2d} downlink service to mobile users on the ground, which are organized into quasi-Earth-fixed cells following the 3GPP definition~\cite{TS38.300}. The constellation comprises \gls{vleo} satellites operating in K-band and \gls{leo} satellites
in S-band. Following ITU-R models~\cite{ITU-rain}, the K-band links experience severe rain-induced attenuation, while S-band links are largely unaffected. The main contributions of this paper are:
\begin{itemize}
    \item We propose a \gls{dt} framework for prediction-based resource allocation in a multi-band \gls{ntn} scenario. The framework comprises a clustered rain model, the scheduling of synchronization phases, and the formulation of an optimization problem for providing a minimum \gls{qos} (i.e., average throughput) to the users on ground.
   
    \item We propose four different \gls{dt}-based prediction variants: \gls{zoh}, \gls{mc}, Soft- and Hard-\gls{mlp} and evaluate the prediction accuracy for a given synchronization staleness (i.e., the interval elapsed since the last synchronization event) under the satellite and rain dynamics, including an analytical characterization of how quickly the information obtained at synchronization decorrelates.
    \item We formulate a proportional-fair resource allocation problem subject to a minimum per-user throughput, driven by the \gls{dt} variants' predicted spectral efficiency. 
\end{itemize}

The results of the \gls{dt}-based resource allocation are compared with the physical twin with perfect knowledge and a pilot-based \gls{swp} baseline. 
Our results show that Soft-\gls{mlp} achieves the most accurate rain prediction, with a violation excess below 2\% for up to $5$ minutes of staleness. Moreover, given accurate synchronization, \gls{dt}-based \gls{ra} outperforms \gls{swp} for staleness of up to $6.5$ and $9.5$ minutes with pilot lengths of $256$ and $128$ symbols, respectively, while avoiding the short service interruptions caused by pilot transmission.

\section{System model}\label{sec:systemmodel}

We consider a scenario where a multi-layer constellation provides direct downlink communication to mobile users on ground. The constellation consists of $S_v$ \gls{vleo} satellites operating in K-band and $S_l$ LEO satellites operating in S-band to serve users within a pre-defined geographical region, organized into $C$ cells following the quasi-Earth fixed cell scenario defined by 3GPP~\cite{3GPPTR38.821}. We denote the set of satellites as $\set{S}$, set of cells as $\set{C}$, and the number of active users in cell $c \in C$ as $M_c$. 

The system operates in discrete time, with slots of duration $T_F$ indexed by $k \in \{0, 1, 2, \dots\}$, each comprising $N_T = \lfloor T_F / T \rfloor$ 
\gls{ofdma} frames of duration $T$~ms. The bandwidth available to satellite $s \in \mathcal{S}$ is $B_s$~Hz.
Satellite positions and rain characteristics are updated at the beginning of each slot and remain fixed for its duration. Thus, the free-space path loss between cell $c$ and satellite $s$ at $k$-th time slot is given by

\begin{equation}
   \set{L}_{s,c}(k) = \left(4 \pi d_{s,c}(k) f_s\right)^2 v_0^{-2},
   \label{eq:loss}
\end{equation}
where $d_{s,c}(k)$ is the maximum distance between satellite $s$ and any point in cell $c$ at the beginning of slot $k$, $f_s$ is the carrier frequency used by satellite $s$, and $v_0$ is the speed of light. The received \gls{snr} of any user in cell $c$ from satellite $s$ at slot $k$ is at least 
\begin{equation}
    \gamma_{s,c}(k)=\frac{P_\text{tx} G_\text{s} G_\text{gnd}}{\set{L}_{s,c}(k) A_{s,c}(k)\,\ell\,\sigma_s^2},
    \label{eq:snr}
\end{equation}
where $P_\text{tx}$ is the transmission power of the satellites and $G_s$ and $G_\text{gnd}$ are the antenna gains of satellite $s$ and devices on ground, respectively. $\sigma_s^2 = N_0 B_s$ is the noise power, where $N_0$ is the noise power spectral density, and $\ell \geq 1$ is an implementation loss factor. $A_{s,c}$ is the atmospheric attenuation due to rain between satellite $s$ and cell $c$ during time slot $k$, given as
\begin{equation} \label{eq:atm-loss}
    A_{s,c}(k) = 10^{\mu_s \, \left[\varrho_c\left(k\right)\right]^{\omega_s} \tilde{d}_{s,c}(k)/10},
\end{equation}
where $\mu_s$ and $\omega_s$ are empirical coefficients that depend on $f_s$ and the polarization of the signal transmitted by the satellite $s$~\cite{ITU2005}; $\varrho_c(k)$ is the rainfall intensity in mm/h for cell $c$, and $\tilde{d}_{s,c}(k)$ is the distance along the line-of-sight 
path between the ground terminal in cell $c$ and the rain height in 
km, with $A_{s,c}(k) = 1$ for S-band, as the signals at this frequency are not attenuated by water particles.

The achievable spectral efficiency for the link between satellite $s$ and cell $c$ at slot $k$ is then derived from the Shannon capacity formula as 
\begin{equation}
    r_{s,c}(k) = \log_2\left(1 + \gamma_{s,c}(k)\right),
    \label{eq:se}
\end{equation}
and the throughput provided by satellite $s$ to cell $c$ is
\begin{equation}
    R_{s,c}(k) = \frac{N_{s,c}(k)}{N_T} \cdot \frac{B_s}{M_c} \cdot r_{s,c}(k),
    \label{eq:throughput}
\end{equation}
where $N_{s,c}(k) \in \{0, 1, \dots, N_C\}$ is the number of \gls{ofdma} frames allocated to the link between satellite $s$ and cell $c$ at slot $k$, $N_C=N_T-N_s$ is the total number of communication frames available per slot, a fixed amount of frames $N_s$ are allocated for sensing, and $B_s$ is the bandwidth of satellite $s$. 

When sensing is performed, the $N_s$ sensing frames of slot $k$ carry known pilot symbols, from which the \gls{snr} $\hat{\gamma}_{s,c}(k)$ of each K-band link is estimated using the \gls{mle}~\cite{leyva-mayorgaISACPoweredDistributedMatching2025}, i.e., for the $S_v$ \gls{vleo} satellites. The links of the $S_l$ \gls{leo} satellites are assumed to be perfectly known, as they are not affected by rain.  
Estimates are available for all visible K-band links in every slot, since each satellite sweeps its $N_B$ beams over its visible cells in successive rounds of $L_p$ pilot symbols within the $N_s$ sensing frames.

\subsection{Discrete-time clustered rain model}

The system is affected by rain modeled following a discrete-time model where storm centers are distributed according to a homogeneous \gls{ppp} with density $\lambda_\text{rain}$ storms/\SI{}{\kilo\metre\squared}. The number of storms within the pre-defined area is the random variable $N_\text{rain}$. Each storm $r \in \{1, 2, \dots, N_{\text{rain}}\}$ at slot $k$ is described by the vector
\begin{equation}
    X_r(k) = \big( z_r(k),\, d_r,\, \varrho_r(k),\, \alpha_r(k) \big),
\end{equation}
where $z_r(k)$ is the storm center, $d_r$ its radius, $\varrho_r$ its rain intensity, and $\alpha_r(k) \in \{0,1\}$ its activity state, with $\alpha_r(k)=1$ if the storm is active and $0$ otherwise. The radius and intensity are i.i.d exponentially distributed with means $\overline{d}$~km and $\overline{\varrho}$~mm/h, respectively. 
The state of each storm evolves according to the following \gls{dtmc}
\begin{equation}
P_\text{rain} = 
    \begin{bmatrix}
    1-p_\text{on} & p_\text{on}\\
    p_\text{off} & 1-p_\text{off},
    \end{bmatrix}
\end{equation}
where $p_\text{on} = 1 - e^{-T_F/\beta}$ is the activation probability and $p_\text{off} = 1 - e^{-T_F/\varepsilon}$ is the deactivation probability, with $\beta$ being the mean inter-arrival time and $\varepsilon$ the mean storm duration ~\cite{cowpertwaitGeneralisedSpatialTemporal1995}, expressed in the same time unit as $T_F$. The intensity of each storm when active is static for all $k$ slots.  While active, each storm center is advected by a global velocity vector $v$, such that the center position at slot $k$ is $z_r(k+1) = z_r(k)+v \cdot T_F$. 

Let $\mathcal{R}_c(k) = \{ r \in [N_\text{rain}] : \lvert z_c - z_r(k) \rvert \leq d_r$ be the set of storms covering cell $c$, where $z_c$ is the reference point of cell $c$. With the set $\mathcal{R}_c(k)$ the rainfall intensity is
\begin{equation}
    \varrho_c(k) = \sum_{r \in \mathcal{R}_c(k)} \alpha_r(k)\varrho_r(k).
\end{equation}

\subsection{Digital Twin (DT) rain prediction}

The clustered rain model serves as the \gls{pt}. The \gls{dt} maintains its own estimate of each storm $r \in [N_\text{rain}]$, 
\begin{equation}
    \hat{X}_r(k) = \big( \hat{z}_r(k),\, d_r,\, \varrho_r,\, \hat{\alpha}_r(k) \big),
\end{equation}
and is synchronized with the \gls{pt} at $k = 0$ to create a complete copy, i.e., $\hat{X}_r(0) = X_r(0)$ for all $r  \in [N_\text{rain}]$ and thus for each property $\hat{\varrho}_c(0) = \varrho_c(0)$ for all $c \in \set{C}$. The radius $d_r$ and intensity $\varrho_r$ are static and thus known for all storms exactly after synchronization. The state of each \gls{dt} evolves independently using its own model for all $k > 0$ without access to the perfect state of the \gls{pt}.  

The aim of the \gls{dt} is to avoid frequent synchronization by performing prediction on the evolution of the rain model. This prediction is then used to estimate the rain rate of storm $r$ as $\hat{\varrho}_r(k) = \hat{\alpha}_r(k)\,\varrho_r$, and for cell $c$ at each $k$ step as 
\begin{equation}
    \hat{\varrho}_c(k) = \sum_{r\in\mathcal{R}_c} \hat{\varrho}_r(k),
\end{equation}
which is ultimately used to compute the estimated attenuation due to rain for each satellite-cell pair $\hat{A}_{s,c}(k)$ at this time slot. The \gls{dt} obtains $\hat{\alpha}_r(k)$ using one of the following methods.

\textbf{\Gls{zoh}:} A simple baseline, where the synchronized state is frozen at $k = 0$ for all future slots, i.e.\ $\hat{\alpha}_r(k) = \alpha_r(0)$ and $\hat{z}_r(k) = z_r(0)$ for all $k > 0$. This serves as a reference for how long the synchronized state remains valid. 

\textbf{\Gls{mc}:} The \gls{mc} \gls{dt} variant simulates its own realization of the \gls{dtmc}, starting from the synchronized state. At each subsequent slot each storm state is drawn from a Bernoulli trial with probability
\begin{equation}
    \Pr\left(\hat{\alpha}_r(k+1)=1\right)
    =(1-\hat{\alpha}_r(k))p_\text{on}+\hat{\alpha}_r(k)(1-p_\text{off})
\end{equation}

\textbf{\Gls{mlp}:} Two sub-variants are considered, both computing the $k$-step state probability as $\hat{\bm{\alpha}}_r(k) = \bm{\alpha}_r(0)\,P_\text{rain}^k$, where $P_\text{rain}^k$ is the $k$-th power of the transition matrix, considering only active storms at $k=0$ and setting all other storms to inactive as birth locations are unknown. The Hard-\gls{mlp} variant applies a threshold $\tau = 0.5$ to obtain a binary prediction
\begin{equation}
    \hat{\alpha}^\text{H}_r(k) = \mathbf{1}\left[\hat{\bm{\alpha}}_r(k)_1 \geq \tau\right],
\end{equation} 
while the Soft-\gls{mlp} variant instead scales the rain rate directly by the on probability $\hat{\varrho}_r(k) = \hat{\bm{\alpha}}_r(k)_1 \cdot \varrho_r$. Due to the binary threshold in Hard-\gls{mlp}, it predicts all storms as inactive once $(1-p_\text{off})^k < \tau$, after which the rain map is fully zeroed. 

\begin{figure}
    \centering
    \includegraphics[width=1\linewidth]{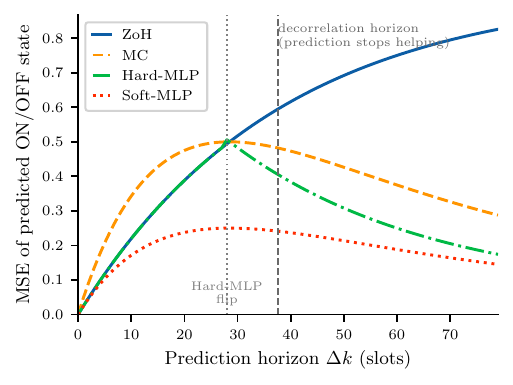}
    \caption{Prediction error of \gls{zoh}, \gls{mc}, Soft-/Hard-\gls{mlp} in estimating storm ON/OFF state vs prediction horizon $ \Delta k $, using the second eigenvalue $\lambda_2$ of $P_\text{rain}$}
    \label{fig:analytic_prediction}
\end{figure}

How quickly the \gls{dt} loses the information obtained at synchronization can be quantified by the second eigenvalue of $P_\text{rain}$, $\lambda_2 = 1 - p_\text{on} - p_\text{off}$. The resulting prediction error with respect to the \gls{pt} is shown in Fig.~\ref{fig:analytic_prediction}. The error of ZoH increases over the entire prediction horizon, and Hard-MLP follows it until collapsing at $\Delta k = 28$, where all storms are predicted to turn off. Soft-MLP performs best, as scaling the rain rate by the survival probability limits its peak \gls{mse} of the predicted state to approximately $0.25$, while the other methods reach at least $0.5$.

\section{Resource allocation optimization }\label{sec:optimization}

In this section, we formulate the resource allocation problem and define the methodology for comparing the \gls{dt} variants against the \gls{pt} oracle. The \gls{dt} variants produce, at each time slot $k$, a prediction of the rain attenuation for every satellite-cell pair based on the active storms $\hat{A}_{s,c}(k)$. Substituting $\hat{A}_{s,c}(k)$ into \eqref{eq:snr} and \eqref{eq:se} yields the \gls{dt}-predicted spectral efficiency $\hat{r}_{s,c}(k)$, which replaces the true $r_{s,c}(k)$ during \gls{ra}. This removes the per-slot sensing overhead, at the cost of prediction error that grows with staleness $\Delta k$. 

The proposed optimization problem allocates available resources from the visible satellites $\set{S}_\text{vis}(k) \subseteq \set{S}$ to the active users $M_c$ in each cell $c$ within the predefined area, where $N_B$ denotes the number of beams per satellite, $R_{s,c}(k)$ is given by \eqref{eq:throughput}, and $R_\text{min}$ is the minimum per-user throughput requirement:

\begin{IEEEeqnarray}{rll}
\max_{\{N_{s,c}(k)\}} \quad & \IEEEeqnarraymulticol{2}{l}{\sum_{c \in \set{C}} M_c \log\left(1 + \sum_{s \in \set{S}_\text{vis}(k)} R_{s,c}(k)\right)} \label{eq:opt}\\
\text{s.t.} \quad & \sum_{c \in \set{C}} N_{s,c}(k) \leq N_C N_B, \quad& \forall s \in \set{S}_\text{vis}(k) \IEEEyessubnumber
\IEEEeqnarraynumspace \label{eq:opt_c1}\\
& 0 \leq N_{s,c}(k) \leq N_C, \quad& \forall s, c \IEEEyessubnumber \label{eq:opt_c2}\\
& \sum_{s \in \set{S}_\text{vis}(k)} R_{s,c}(k) \geq R_\text{min}, \quad& \forall c \in \set{C} \IEEEyessubnumber
\label{eq:opt_c3}\\
& \sum_{s \in \set{S}_\text{vis}(k)} \mathbf{1}\left[N_{s,c}(k) > 0\right] \leq 1, \quad &\forall c \in \set{C} \IEEEyessubnumber
\label{eq:opt_c4}.
\end{IEEEeqnarray}

The $M_c$-weighted log objective~\eqref{eq:opt} promotes a proportional-fair throughput maximization across cells scaled by their user population, where \eqref{eq:opt_c1} limits each satellite to $N_B$ beams, \eqref{eq:opt_c2} limits a single link to $N_C$ frames, \eqref{eq:opt_c3} guarantees a minimum rate $R_\text{min}$ for all users in each cell and the  \eqref{eq:opt_c4} enforces a one-to-may satellite-to-cell association, i.e., each cell is served by at most one satellite. 

The latter is a non-convex integer problem, which is reformulated using a continuous relaxation $N_{s,c}(k) \in \mathbb{R}_{\geq 0}$, where the solution subsequently rounded to integer allocations.  The optimization is performed iteratively using the method of multipliers, which moves the single-association constraint \eqref{eq:opt_c4} into the objective as an augmented Lagrangian penalty. Since this constraint is non-convex, it is approximated by a reweighted $\ell_1$ surrogate~\cite{candes2008enhancing}, whose weights are updated at each iteration. 
Furthermore, to ensure the feasibility of the solution, the explicit $R_\text{min}$ constraint turned into an implicit constraint by introducing a slack variable $\xi_c \geq 0$ with a linear penalty. For fixed weights and multipliers, the problem is then transformed into the convex subproblem

\begin{IEEEeqnarray}{rll} 
    \maximize_{\{N_{s,c}(k)\}, \, \{\sigma_c\}, \, \{\xi_c\}} \quad & \IEEEeqnarraymulticol{2}{l}{\sum_{c \in \set{C}} M_c \log\left(1 + \hat{R}_c(k)\right)} \notag \\
    & \IEEEeqnarraymulticol{2}{l}{- \sum_{c \in \set{C}} \left[ \lambda_c p_c + \frac{\beta_c}{2} p_c^2 \right] - \kappa \sum_{c \in \set{C}} \xi_c} \label{eq:opt_obj} \\
    \text{s.t.} \quad & 0 \leq N_{s,c}(k) \leq N_C, &\forall s \in \set{S}_\text{vis}(k), \IEEEeqnarraynumspace\notag\\
    & & \forall c \in \set{C}\IEEEyessubnumber \\
    & \IEEEeqnarraymulticol{2}{l}{\sum_{c \in \set{C}} N_{s,c}(k) \leq N_C N_B,} \notag\\ 
    & &\forall s \in \set{S}_\text{vis}(k) \IEEEeqnarraynumspace\IEEEyessubnumber\\
    & \hat{R}_c(k) \geq R_\text{min} - \xi_c, \quad& \forall c \in \set{C} \IEEEyessubnumber\\
    & -1 \leq \sigma_c \leq 0, \quad &\forall c \in \set{C} \IEEEyessubnumber\\
    & \xi_c \geq 0, \quad &\forall c \in \set{C} \IEEEyessubnumber
\end{IEEEeqnarray}

where 
\begin{IEEEeqnarray}{rl}
\hat{R}_c(k) &= \sum_{s \in \set{S}_\text{vis}(k)} \hat{R}_{s,c}(k),\\
    p_c &= \sum_{s \in \set{S}_\text{vis}(k)} w_{s,c} N_{s,c}(k) + \sigma_c,
\end{IEEEeqnarray} 
 with $w_{s,c} = 1/(\tau_w + N^{(i-1)}_{s,c})$ the weights from iteration $i-1$, such that $p_c = 0$ corresponds to $\sum_s w_{s,c} N_{s,c}(k) \leq 1$, $\lambda_c$ and $\beta_c$ are the multiplier and penalty parameter of cell $c$, and $\kappa$ weights the $R_\text{min}$ violation. Since $\kappa$ is fixed, $\xi_c$ is determined within each subproblem and requires no update. 

\subsection{Multiplier Update Process}
The Lagrange multipliers in the penalty terms for the satellite-to-cell association are initialized to zero and updated after solving the subproblem in each iteration $i$ as:
\begin{equation}
    \lambda_c^{(i+1)} = \max\left(0, \, \lambda_c^{(i)} + \beta_c^{(i)} v_c^{(i)} \right),
\end{equation}
where $v_c^{(i)} = \max\big(0,\, \sum_{s} w_{s,c} N_{s,c}^{(i)} - 1\big)$ is the violation of the single association approximation. The penalty parameter starts at $\beta_c^{(0)} = \beta_0$ and is increased by a factor of 5 in each iteration in which cell $c$ is in violation, until the penalty hits the cap at $10^7 \beta_0$, and the weights $w_{s,c}$ are updated accordingly.

\subsection{Stopping criterion}
The iterations stop when the iteration limit $I_\text{max}$ is reached or when both of the following criteria hold simultaneously, signaling that the solution has converged to the pre-defined tolerance level. First, the resource allocation has stabilized,
\begin{equation}
    \sum_{s,c} \left| N_{s,c}^{(i)} - N_{s,c}^{(i-1)} \right| < S N_B N_C \, \epsilon_\text{tol},
\end{equation}
with $S = |\set{S}_\text{vis}(k)|$. Second, the single-association approximation is nearly satisfied,
\begin{equation}
    \max_{c} \sum_{s} w_{s,c} N_{s,c}^{(i)} < 2 + \epsilon_\text{tol},
\end{equation}
where $\epsilon_\text{tol} = 10^{-2}$. Note that, for convergence purposes, the second criterion allows up to two satellites to serve a single cell. However, single-satellite association is enforced by selecting the satellite with highest estimated rate and discarding the frames allocated by the other satellite.

\section{Results}\label{sec:results}

In this section, we evaluate the \gls{dt} variants in a simulation setup using the parameters listed in Table~\ref{tab:sim_params}. For each \gls{dt} variant, the resource allocation problem is solved using the \gls{dt}-predicted rates, while the performance is measured on the true rates of the \gls{pt}. The term $R_\text{min}$ \emph{violation rate} is defined as the fraction of cells within the predefined area where users are receiving less than $R_\text{min}$. The \gls{dt} variants are compared against two baselines: 1) \gls{pt}-perfect, which has perfect knowledge of the rain map, and 2) \gls{swp}, which estimates the rates in every slot using pilots. Results are averaged over 10 random seeds with 95\% confidence intervals.%

\begin{table}[t]
\renewcommand{\arraystretch}{1.1}
\centering
\caption{Simulation parameters}
\begin{tabular}{@{}lccc@{}}
    \toprule \textbf{Parameter} & \textbf{Symbol} & \multicolumn{2}{c}{\textbf{Value}} \\\midrule 
   \textbf{Orbital shells} &$i$& LEO &VLEO\\\midrule
     Center frequency [GHz] & $f_i$ & $2$ & $20$\\
     Bandwidth [MHz]  & $B_i$ & $30$ & $500$ \\ 
     Satellite antenna gain [dBi] & $G_{s,c}$ & $30$ & $38.5$\\
     Total number of satellites & $S_i$ & $720$ & $1584$\\
     Number of orbital planes & $O_i$  & $36$& $72$\\
     Altitude of deployment [km] & $h_i$  & $570$& $200$\\
     Inclination [deg] & $\delta_i$  & $70$& $53$\\
     Transmission power [W] &$P_i$ & $75$ & $75$\\ 
     Pointing loss [dB]  & $\varphi_\text{dB}$ & $0.3$ & $0.3$\\
     Minimum elevation angle [deg] & $\eta_\text{min}$ & $25$ & $25$\\ 
     Number of beams per satellite & $\beta_i$ & $19$ & $19$\\
    \midrule
    \textbf{Ground segment}\\
    \midrule
    Number of cells in the area & $C$ & \multicolumn{2}{c}{$3154$}\\  
    Antenna gain [dBi] & $G_\text{gnd}$& \multicolumn{2}{c}{$0$}\\
    Noise spectral density [dBm/Hz] & $N_{0,\text{dB}}$ & \multicolumn{2}{c}{$-166.98$}\\ 
    Population per cell $c$ & $M^\text{max}_c$ & \multicolumn{2}{c}{From~\cite{CIESIN}}\\
    Ratio of active users & $\alpha_c$ & \multicolumn{2}{c}{$0.001$}\\
\midrule 
\textbf{Rain parameters}\\\midrule
     Storm density (PPP) [storms/km$^2$] & $\lambda_\text{rain}$ &\multicolumn{2}{c}{$8.46\times10^{-4}$}\\
     Rain height [km] & $h_r$ & \multicolumn{2}{c}{$4$}\\
     Mean rain intensity [mm/h]& $\overline{\varrho}$ & \multicolumn{2}{c}{$8.77$}\\
     Mean storm radius [km] & $\overline{d}_r$ & \multicolumn{2}{c}{$22.6$}\\ 
     Mean storm duration [h] & $\varepsilon$ & \multicolumn{2}{c}{$0.333$}\\ 
     Mean period between rain episodes [h] & $\beta$ & \multicolumn{2}{c}{$5.376$}\\
     \midrule
    \textbf{Frame structure}\\
     \midrule
     Frame duration [s] & $T_F$ &\multicolumn{2}{c}{$30$}\\
     \gls{ofdma} frame duration [ms] & $T$ & \multicolumn{2}{c}{$10$}\\
     Pilot length [symbols] & $L_p$ & \multicolumn{2}{c}{$\{128, 256\}$}\\ 
     Sensing frames per slot (\gls{swp}) & $N_s$ & \multicolumn{2}{c}{$2$}\\
     \bottomrule
\end{tabular}
\label{tab:sim_params}
\vspace{-10pt}
\end{table}

\begin{figure}[h]
    \centering
    \includegraphics[width=\linewidth]{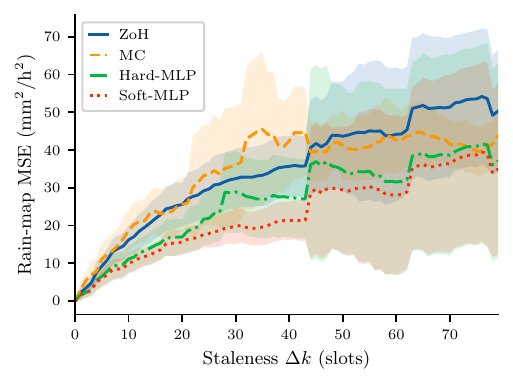}

    \caption{Rain-map \gls{mse} as a function of staleness $\Delta k$ for each \gls{dt} variant. The error increases with staleness across all variants with Soft-\gls{mlp} achieving the lowest error.}
    \label{fig:rain_mse}
\end{figure}

\begin{figure}[t]
    \centering
    \includegraphics[width=1\linewidth]{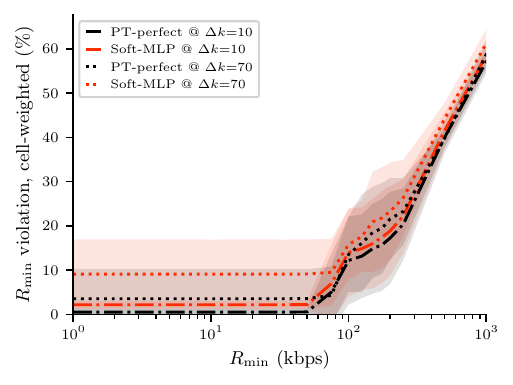}

    \caption{Violation rate as a function of $R_\text{min}$ for Soft-\gls{mlp} and \gls{pt}-perfect at $\Delta k = \{10,70\}$. The violation rate is stable up to approximately 100~kbps.}%
    \vspace{-0.5em}
    \label{fig:viol_feasibility}
\end{figure}

\begin{figure}[t]
    \centering
    \includegraphics[width=0.9\linewidth]{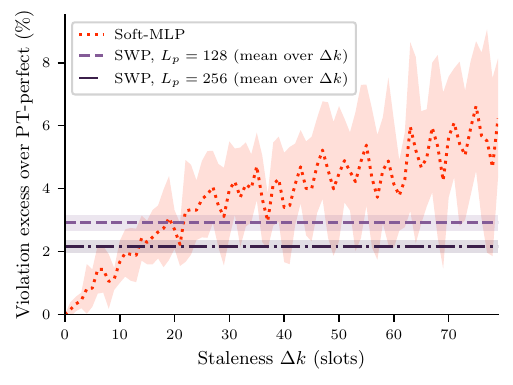}\vspace{-0.2em}
    
    \caption{Violation excess for $R_\text{min} = 10$ kbps over \gls{pt}-perfect vs.\ staleness $\Delta k$ for Soft-\gls{mlp} and \gls{swp}  with $L_p \in \{128, 256\}$.}
    \label{fig:pt-dt-isac_10kbps_diff}
\end{figure}

The raw prediction accuracy of each \gls{dt} variant against the \gls{pt} over staleness $\Delta k$, i.e., the number of slots elapsed since synchronization, is shown in Fig.~\ref{fig:rain_mse}. Consistent with the analytical results in Fig.~\ref{fig:analytic_prediction}, it is observed that the Soft-\gls{mlp} predictor achieves the lowest mean prediction error among the variants, and is therefore used as the \gls{dt} in the $R_\text{min}$ sweep Fig.~\ref{fig:viol_feasibility} and the \gls{swp} comparison Fig.~\ref{fig:pt-dt-isac_10kbps_diff}. 
The wide confidence intervals reflect the variability between storm realizations.

Fig.~\ref{fig:viol_feasibility} shows the $R_\text{min}$ violation rate for the Soft-\gls{mlp} and \gls{pt}-perfect both at $\Delta k = 10$ and $\Delta k = 70$ over $R_\text{min}$, where \gls{pt}-perfect is shown at the same $\Delta k$ since its violation rate varies slightly with the rain conditions of each slot.
The violation rate remains low and stable up to approximately $100$ kbps, within which it can be seen that the violations of Soft-\gls{mlp} grow with staleness $\Delta k$. Beyond the $100$ kbps threshold, the violations of both increase rapidly, as the resource allocation becomes capacity limited and the benefit of perfect rain knowledge diminishes. We set $R_\text{min} = 10$ kbps in the remaining results, as it lies within the stable region.

\begin{figure}[h]
    \centering
    \vspace{-0.5em}
    \includegraphics[width=\linewidth]{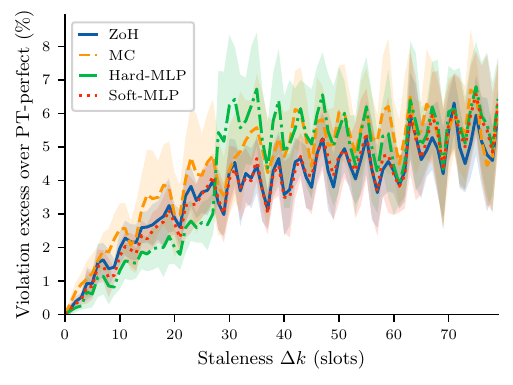}

    \caption{Violation excess for $R_\text{min} = 10$ kbps over \gls{pt}-perfect vs. staleness $\Delta k$ for each \gls{dt} variant as a function of staleness $\Delta k$ from 0 to 75. The excess increases steadily until $\Delta k \approx 40$, after which it levels off at around 5 to 6\%.}%

    \label{fig:excess_dk}
\end{figure}

Fig.~\ref{fig:excess_dk} shows the violation excess of each \gls{dt} variant with respect to \gls{pt}-perfect at $R_\text{min} = 10$ kbps as a function of staleness $\Delta k$. The excess increases with $\Delta k$ for all variants, with only small differences between them, reaching approximately $5$ to $6$\% at $\Delta k = 70$, i.e., about $35$ minutes after synchronization. Despite their differences in rain estimation in Fig.~\ref{fig:rain_mse}, the variants perform similarly with overlapping confidence intervals. This is attributed to the presence of storm rebirths in the \gls{pt} that none of the \gls{dt} variants model. Consequently, \gls{dt} variants converge towards predicting little rain.
The main exception is the rapid increased excess for Hard-\gls{mlp} after collapsing at $\Delta k \approx 28$, when all storms are predicted to be inactive.%
This indicates that the predictions of all variants, including the frozen rain map of \gls{zoh}, are no more useful for allocation than assuming no rain.

To evaluate  \gls{dt}-based prediction as an alternative to periodic sensing, Fig.~\ref{fig:pt-dt-isac_10kbps_diff} compares Soft-\gls{mlp} against \gls{swp} with $N_s=2$ frames for sensing in every slot using pilot lengths $L_p = 128$ and $L_p = 256$ as in~\cite{leyva-mayorgaISACPoweredDistributedMatching2025}.
The rain estimation of \gls{swp}, and thus its violation excess, is independent of staleness $\Delta k$. For $L_p = 128$ and $L_p = 256$, the excess is approximately $2.9$ and $2.2$ percentage points, respectively.
Soft-\gls{mlp} achieves a lower violation excess than \gls{swp} for staleness up to approximately $9.5$ minutes for $L_p = 128$, and $6.5$ minutes for $L_p = 256$, assuming perfect synchronization of the \gls{dt}. Hence, \gls{swp} performs well in terms of average violations with long pilots, but pilot transmission creates frequent short service interruptions that can be avoided by prediction.

\section{Conclusion}\label{sec:conclusion}

In this paper, we proposed \glspl{dt}-based rain prediction as a low-overhead alternative to frequent sensing for rain-aware resource allocation. 
We introduced and evaluated four \gls{dt} variants for predicting a clustered rain model for users within Europe in a dual-band \gls{ntn}. Among these variants, Soft-\gls{mlp} achieved the most accurate rain prediction, consistent with the analytical results, as it minimizes the mean squared prediction error by predicting the expected storm state. 
The formulated resource allocation problem, which includes an $R_\text{min}$ guarantee for all users, showed a stable operating regime up to approximately 100~kbps, beyond which the system becomes capacity-limited and rain knowledge no longer reduces violations. 
The $R_\text{min}$ violation excess over \gls{pt}-perfect increases with staleness for all \gls{dt} variants. It remains below 2\% within $5$ minutes and levels off at  5 to 6\% after $20$ minutes, when all variants converge to the level of an allocation without rain knowledge. 

Compared with the \gls{swp} baseline, Soft-\gls{mlp} achieved a lower violation excess for staleness up to $6.5$ and $9.5$ minutes with pilot lengths $L_p = 256$ and $L_p = 128$ symbols, respectively. Beyond these intervals, \gls{swp} performs better in terms of violation excess, but transmitting the pilots in every slot leads to frequent short service interruptions, which \gls{dt}-based prediction avoids. This comparison assumes perfect and cost-free synchronization of the \gls{dt}, as it gets perfect rain information at synchronization.     

Future work will focus on increasing the fidelity of the \gls{pt} rain model using nowcasting methods, improving the \gls{dt} model dynamics, and developing strategies to balance prediction accuracy and the cost of \gls{dt} creation and synchronization.%

\section{Acknowledgement}
This work was supported by Danmarks Frie Forskningsfond (DFF) Project ``3D-Twin'' Grant 10.46540/4264-00153B.

\bibliographystyle{IEEEtran}
\bibliography{bib}

@article{TS38.300,
	author = {3GPP},
	month = oct,
	journal = {TR 38.300 V17.2.0},
	title = {{5G; NR and NG-RAN overall description; Stage-2}},
	year = {2022}
}

@article{3GPPTR38.821,
author = {3GPP},
journal = {TR 38.821 V16.0.0},
title = {Solutions for {NR} to support non-terrestrial networks {(NTN)}},
year = {2019},
month=dec
}

@online{CIESIN,
author={{CIESIN - Columbia University}},
year = {2016},
title ={{Gridded Population of the World}, Version 4 {(GPWv4)}: Population Count Adjusted to Match 2015 Revision of {UN WPP} Country Totals},
address={NASA SEDAC},
note = {Accessed: October 28, 2022},
url={https://sedac.ciesin.columbia.edu/data/collection/gpw-v4/sets/browse},
}

@standard{ITU-rain,
organization={ITU-R},
type= {Rec.},
number={P.838-3}, 
title={Specific attenuation model for rain for use in prediction methods}, 
year={2005},
month=aug,
}

@inproceedings{leyva-mayorgaISACPoweredDistributedMatching2025,
    author    = {Leyva-Mayorga, Israel and Pandey, Shashi Raj and Popovski, Petar and Saggese, Fabio and Soret, Beatriz and Stefanovic, Cedomir},
    title     = {{ISAC}-Powered Distributed Matching and Resource Allocation in Multi-band {NTN}},
    booktitle = {Proc.\ Asilomar Conf.\ Signals, Systems, and Computers},
    year      = {2025},               
    doi       = {10.48550/arXiv.2512.02843},
}

@article{jonesCharacterisingDigitalTwin2020,
    author  = {Jones, David and Snider, Chris and Nassehi, Aydin and Yon, Jason and Hicks, Ben}, 
    title   = {Characterising the {Digital Twin}: {A} Systematic Literature Review},
    journal = {CIRP J.\ Manuf.\ Sci.\ Technol.},                                      
    year    = {2020},                                        
    volume  = {29},                                    
    pages   = {36--52},               
    doi     = {10.1016/j.cirpj.2020.02.002},
}

@article{cowpertwaitGeneralisedSpatialTemporal1995,                           
    author  = {Cowpertwait, P. S. P.},
    title   = {A Generalized Spatial--Temporal Model of Rainfall Based on a Clustered Point Process},                                          
    journal = {Proc.\ Roy.\ Soc.\ London},                                      
    year    = {1995},                                       
    volume  = {450},                                      
    number  = {1938},                                  
    pages   = {163--175},                                                       
}

@techreport{ITU2005,                     
    author      = {{ITU-R}},
    title       = {Specific Attenuation Model for Rain for Use in Prediction Methods},
    institution = {International Telecommunication Union},                                  
    year        = {2005},                               
    number      = {P.838-3},                        
    type        = {Recommendation},                                                       
}

@ARTICLE{Al-25,
  author={Al-Hraishawi, Hayder and Alsenwi, Madyan and Ur Rehman, Junaid and Lagunas, Eva and Chatzinotas, Symeon},
  journal={IEEE Communications Magazine}, 
  title={Digital Twin for Enhanced Resource Allocation in {6G} Non-Terrestrial Networks}, 
  year={2025},
  volume={63},
  number={3},
  pages={47-53},
  doi={10.1109/MCOM.001.2400211}}

@article{candes2008enhancing,
  title={Enhancing sparsity by reweighted l 1 minimization},
  author={Candes, Emmanuel J and Wakin, Michael B and Boyd, Stephen P},
  journal={Journal of Fourier analysis and applications},
  volume={14},
  number={5},
  pages={877--905},
  year={2008},
  publisher={Springer}
}

@INPROCEEDINGS{Tijana26,
  author={Devaja, Tijana and Petkovic, Milica and Leyva-Mayorga, Israel and Vukobratovi\'c, Dejan and Stefanovi\'c, \v Cedomir},
  booktitle={Proc. IEEE International Conference on Communications Workshops (ICC Workshops)}, 
  title={Sensing Assisted Satellite Backhaul with {FBL} {UL} and Broadcast {DL} for Massive {IoT}}, 
  year={2026},
  volume={},
  number={},
  pages={},
  doi={10.1109/ICCWorkshops63917.2026.11586459}}

\end{document}